\documentclass[amsmath,amssymb,amsbsy,reprint,prb,preprintnumbers,showpacs,superscriptaddress]{revtex4-2}
\usepackage{graphicx,color}
\usepackage{dcolumn}
\usepackage{bm}
\usepackage{braket}
\usepackage{mathtools}
\usepackage{ulem}
\usepackage[breaklinks,colorlinks=true,linkcolor=blue,urlcolor=blue,citecolor=blue]{hyperref}
\usepackage{times}
\usepackage{physics}
\usepackage{latexsym}
\usepackage{amsmath, amssymb}
\usepackage{mathtools}
\usepackage{multirow}

\newcommand{\be}{\begin{eqnarray}}
\newcommand{\ee}{\end{eqnarray}}

\renewcommand{\theequation}{\arabic{equation}}

\begin{document}

\title{Trajectory-ensemble interpretation of doubled-state dynamics in monitored quantum circuits}
\date{\today}
\author{Kengo Anzai} 
\affiliation{Department of Applied Physics, Graduate School of Engineering, Tohoku University, Sendai 980-8579, Japan}
\author{Yoshinao Okada} 
\affiliation{Department of Applied Physics, Graduate School of Engineering, Tohoku University, Sendai 980-8579, Japan}
\author{Hinata Yokoyama} 
\affiliation{Department of Applied Physics, Graduate School of Engineering, Tohoku University, Sendai 980-8579, Japan}
\author{Dina Syverud-Lindland}
\affiliation{Department of Applied Physics, Graduate School of Engineering, Tohoku University, Sendai 980-8579, Japan}
\affiliation{Department of Physics, Faculty of Natural Sciences, Norwegian University of Science and Technology, Høgskoleringen 5, 7491 Trondheim, Norway}
\author{Yoshihito Kuno} 
\affiliation{Graduate School of Engineering Science, Akita University, Akita 010-8502, Japan}

\author{Hiroaki Matsueda} 
\affiliation{Department of Applied Physics, Graduate School of Engineering, Tohoku University, Sendai 980-8579, Japan}
\affiliation{Center for Science and Innovation in Spintronics, Tohoku University, Sendai 980-8577, Japan}

\begin{abstract}
We formulate a deterministic nonlinear Kraus evolution in a doubled Hilbert space for discrete monitored quantum circuits. 
By imposing the same measurement record on the two replicas, the doubled Kraus map becomes non-trace-preserving, and its normalization generates a nonlinear discrete-time evolution. 
We show that this dynamics has an exact trajectory interpretation: 
Observables evaluated in the doubled formulation correspond to averages over a reweighted ensemble with "squared-Born probabilities", $\tilde p_c=p_c^2/\sum_{c'}p_{c'}^2$. 
As a concrete application, we study purification from a maximally mixed state.
We verify that stabilizer simulations with squared-Born reweighting reproduce the behavior of purity obtained from the deterministic nonlinear evolution.
We further carry out a comparison with Born-rule averaging at the same system size and evolution time. We find that squared-Born weighting suppresses purification at intermediate measurement probabilities compared with conventional Born-rule averaging. 
The finite-size results of the deterministic nonlinear Kraus evolution show signatures of a purification phase transition without stochastic trajectory sampling. The single-shot nonlinear deterministic Kraus dynamics gives an alternative way to observe and capture the phase transition.
\end{abstract}


\maketitle
\section{Introduction}
Monitored quantum many-body dynamics is naturally described by an ensemble of quantum trajectories conditioned on individual measurement records \cite{Dalibard1992,lidar2020,Breuer_text,Fisher_annurev}. A hybrid quantum circuit provides a representative setting for such trajectory dynamics. Unitary gates generally spread entanglement, whereas local measurements stochastically applied break entanglement. The competition between the two processes produces measurement-induced phase transitions (MIPTs) between phases with distinct entanglement structures 
\cite{Skinner2019,fisher_2019,Vasseur2019,Chan2019,Jian2020,Bao2020,Gullans2020-probe,Zabalo2020,Block2022,sharma2022,Bao2024}.
For mixed initial states, monitored dynamics can also exhibit purification phase transitions
\cite{Gullans2020,Gopalakrishnan2021,Zabalo2023,Weinstein2024,Anzai2026}.
The purification phase transitions characterize the time scale over which measurements purify an initially mixed state and are closely related to the MIPTs \cite{Gullans2020}.

Measurement outcomes are sampled according to the Born rule, making the dynamics stochastic.  
Each measurement record defines a quantum trajectory. 
In observing the system through some physical quantities, there is an important point; trajectory averaging and state averaging are generally inequivalent for nonlinear physical observables \cite{Fisher_annurev}.
Let $c$ label a trajectory, and let $\rho_c$ and $p_c$ denote the corresponding conditional state and its Born probability.
For an observable $F$ nonlinear to $\rho_c$, there is inequivalence
$\sum_c p_c F(\rho_c)
\neq
F\!\left(
\sum_c p_c\rho_c
\right)$.
The MIPT and purification phase transition can be captured by quantities of the left-hand side \cite{Fisher_annurev}.
Entanglement entropy and purity are representative of $F$. More specifically, the density matrix on the right-hand side,
$\sum_c p_c\rho_c$, is the trajectory-averaged (unconditioned) state described by Kraus maps or Lindblad equations
\cite{Kraus1971,Breuer_text,GKSL1,GKSL2}.
Because the measurement outcomes are averaged over rather than retained as trajectory labels, this state generally loses the trajectory-resolved information required to diagnose the MIPT and purification phase transition
\cite{Skinner2019,fisher_2019,Gullans2020,Fuji2020}.

Generally, nonlinear trajectory averaged observable $\sum_c p_c F(\rho_c)$ can distinguish different measurement unravelings. 
This is because different measurement schemes can yield the same ensemble-averaged density matrix but different values of nonlinear trajectory observables~\cite{Pinol2024}.
Trajectories determined by measurement outcomes can condition subsequent operations, as in quantum energy teleportation and measurement-based feedback control \cite{Hotta2009,Nambu2010,Wiseman1993}. Moreover, conditioning or postselection on particular measurement records can reveal dynamical behavior absent from the conventional ensemble such as anomalous correlation propagation and non-Hermitian entanglement or purification phase transitions \cite{Ashida2018,Gopalakrishnan2021}. 
The preceding examples highlight the importance of a trajectory-resolved description.

A natural framework for describing such trajectory ensembles is provided by replica-space formulations, which allow nonlinear functions of quantum states to be treated in an enlarged Hilbert space~\cite{CC2004,Jian2020,Li2024,Buchhold2021}.
In monitored systems, replica constructions and related mappings to classical statistical mechanics give important insights in studies of MIPTs and purification phase transitions~\cite{Jian2020,Bao2020,Bao2021,Block2022,Bao2024,Li2024}.
For purity, by doubling the Hilbert space, the nonlinear quantity is  converted into a linear expectation value of the SWAP operator acting on the two copies~\cite{Ekert2002}.
In continuous time, a previous study~\cite{zhou_10.21468/SciPostPhysCore.6.1.023} used a generalized Lindblad equation in a doubled Hilbert space where the dynamics includes both non-integrable Hamiltonian evolution and projective measurements. That study investigated subsystem entanglement starting from a pure product state, using a second-R\'enyi diagnostic that incorporates postselection and normalized squared-Born trajectory weights. However, this continuous-time formulation does not directly describe the stepwise evolution of a discrete-time monitored quantum circuit, in which unitary and measurement operations are applied in successive layers.
Here, we address a purification dynamics of an initially mixed system in discrete-time monitored quantum circuits.
Our primary aim in this work is to construct a deterministic Kraus-type evolution for a circuit step consisting of a unitary layer followed by local measurements, and establish its exact correspondence to a squared-Born-reweighted trajectory ensemble.
We further investigate the evolution numerically. We verify a correspondence between doubled state formulation and circuit dynamics in single state by comparing the deterministic purity with reweighted stabilizer simulations of the Clifford circuit
\cite{gottesman1998heisenbergrepresentationquantumcomputers,aaronson_gotttesman_hysRevA.70.052328}.
We find that compared with conventional Born-rule averaging at the same system size and evolution time, the squared-Born ensemble exhibits a purification crossover shifted toward higher measurement probabilities and a sharper rise in purity. We interpret the sharper crossover as a finite-size signature of a second-R\'enyi-like purification phase transition in the squared-Born ensemble, captured by the single-shot deterministic dynamics without stochastic trajectory sampling.

The rest of this paper is organized as follows. Section~\ref{sec:formulation} introduces the quantum circuit and formulates the nonlinear doubled-state Kraus evolution. 
We derive its trajectory interpretation for the purity. 
In Section~\ref{small_system}, we analyze a minimal two-site, two-step circuit by enumerating all complete measurement trajectories. 
Section~\ref{sec:born-numerics} presents the Born-rule purification results for comparison with the squared-Born ensemble. 
In Section~\ref{numerical_result}, we compare the nonlinear deterministic evolution with reweighted stabilizer simulations and examine how the trajectory weights affect purification.
Finally, Section~\ref{sec:conclusions} presents our discussion and summary.

\section{Formulation of nonlinear deterministic Kraus dynamics\label{sec:formulation}}
We start to explain the formulation of nonlinear Kraus dynamics. This formulation is deterministic and this dynamical equation that we obtain is nonlinear in the density matrix. 

We first present the setup of the quantum circuits used in this work. The circuit is composed of two-qubit Clifford unitary gates and stochastic local projective measurements. Then, we explain the detailed derivation of the formulation of nonlinear Kraus dynamics, which yields the purity corresponding to the reweighted ensemble average of purity over trajectory samples in the stochastic Clifford circuit.

\subsection{Setup of quantum circuit\label{explain-circuit-set-up}}
\begin{figure}[t]
\begin{center} 
\vspace{0.5cm}
\includegraphics[width=9cm]{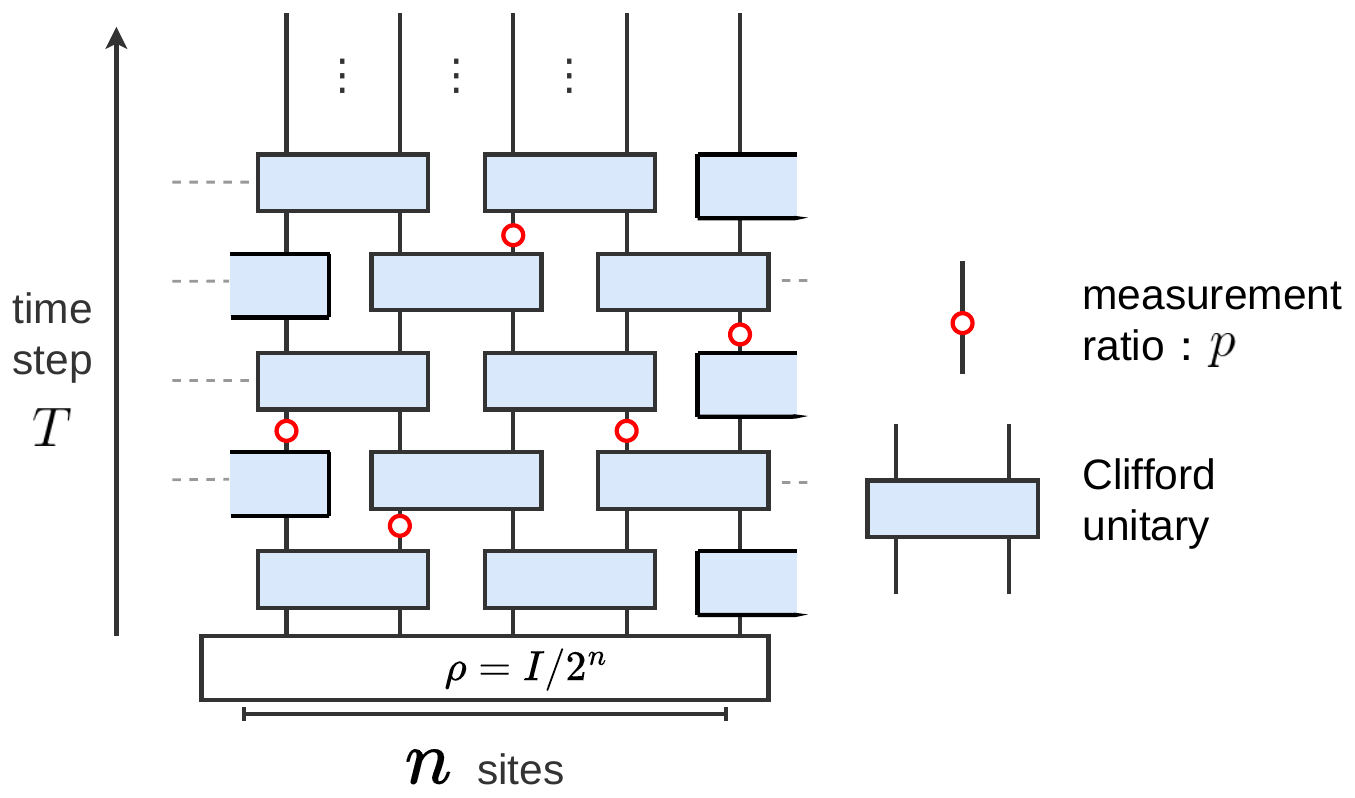} 
\end{center} 
\caption{Schematic of our target quantum circuit. The $n$-site circuit is initialized in the maximally mixed state, $\rho=I/2^n$. 
The blue blocks represent two-site Clifford unitary gates $U_j = \exp[-i\frac{\pi}{4}\,(X_{j} X_{j+1}+Z_{j} Z_{j+1})]$ \cite{unitary-Angelidi2024stabilizationof,uni-algo-6742938}, and the small red circles represent on-site projective measurements of $Z_i$, each performed with probability $p$. One time step consists of a layer of two-site Clifford unitaries followed by a measurement layer; unitary gates within a layer do not overlap.}
\label{Fig1-circuit-setup}
\end{figure}

Our target quantum circuit consists of a one-dimensional chain of $n$ qubits (corresponding to system size) with periodic boundary conditions (PBC), which are imposed throughout this work. In the circuit, we set a maximally mixed initial state $\rho={I}/{2^n}$. Let $j$ label an arbitrary lattice site. We define the two-site unitary gate acting on sites $j$ and $j+1$ as
$U_j = \exp[-i\frac{\pi}{4}\,(X_{j} X_{j+1}+Z_{j} Z_{j+1})]$.
The unitary gates are applied in the brickwork pattern illustrated in Fig.~\ref{Fig1-circuit-setup}. A local projective measurement of $Z_j$ is also performed at site $j$ with probability $p$.
One time step of the circuit includes one unitary layer and one measurement layer illustrated in Fig.~\ref{Fig1-circuit-setup}. This circuit is stochastic in that the local measurement is probabilistically applied for each time step. 
This circuit has a competition between the unitary gates and the measurements. The unitary gates make the system entangled while the measurement cuts the entanglement of the system.
In this circuit, we shall observe how the mixed state behaves from the perspective of purity. 

In the conventional quantum-trajectory approach \cite{fisher_2019,Skinner2019,Bao2020,Fisher_annurev,Gullans2020,Anzai2026}, 
the stochastic circuit is represented by an ensemble of complete measurement records. Let 
$c=(\boldsymbol{m}^{(1)},\ldots,\boldsymbol{m}^{(T)})$
denote a measurement record accumulated over $T$ time steps, where
$\boldsymbol{m}^{(\tau)}$ specifies the measurement events and
outcomes at the $\tau$-th time step. Starting from an initial density matrix $\rho_0$, the unnormalized trajectory state associated with the record $c$ is given by
\begin{eqnarray}
&\tilde{\rho}_c(T)=
K_c(T)\rho_0 K_c^\dagger(T),\:\:K_c(T)=
K_{\boldsymbol{m}^{(T)}}\cdots
K_{\boldsymbol{m}^{(1)}}, \nonumber\\
\label{eq:conventional-trajectory-state}
\end{eqnarray}
where $K_{\boldsymbol{m}^{(\tau)}}$ represents an operation of a single time step in the circuit trajectory.
The Born rule gives the occurrence probability of this trajectory state as $p_c(T)=\operatorname{Tr}\!\left[\tilde{\rho}_c(T)\right]$. 
The corresponding normalized trajectory state is then given by
\begin{equation}
\rho_c(T)
=\frac{\tilde{\rho}_c(T)}{p_c(T)}.
\label{eq:conventional-normalized-state}
\end{equation}

Then, for an observable or state-dependent quantity $O(\rho)$, its
conventional trajectory average is therefore
\begin{equation}
\left\langle O \right\rangle_{p_c}
=\sum_c p_c(T)O\!\left(\rho_c(T)\right).
\label{eq:conventional-born-average}
\end{equation}
Most studies \cite{Skinner2019,fisher_2019,Gullans2020-probe,Gullans2020,Zabalo2023,Weinstein2024,Anzai2026} in hybrid quantum circuits have focused on the quantity $\left\langle O \right\rangle_{p_c}$. 
In what follows, we shall observe a different weighted average for a physical quantity. 

\subsection{Doubled-state formalism and the reweighted trajectory ensemble}
Consider a time-dependent density matrix $\rho(t)$ of the target
$n$-qubit circuit. In this work, we focus on its purity,
\begin{equation}
\mathcal{P}[\rho(t)]
=
\Tr\!\left[\rho^2(t)\right].
\end{equation}
Our aim is to establish a correspondence between the deterministic doubled-state evolution and an ensemble of conventional single-system quantum trajectories. To this end, we identify the probability distribution over complete measurement records encoded by the doubled evolution.

The purity can be expressed as a linear expectation value of the SWAP operator $X$ in the doubled Hilbert space \cite{Ekert2002}:
\begin{equation}
\mathcal{P}(\rho)=\operatorname{Tr}\!\left[X(\rho\otimes\rho)\right].
\label{swap_technique}
\end{equation}

\begin{figure*}[t]
\begin{center} 
\vspace{0.5cm}
\includegraphics[width=16cm]{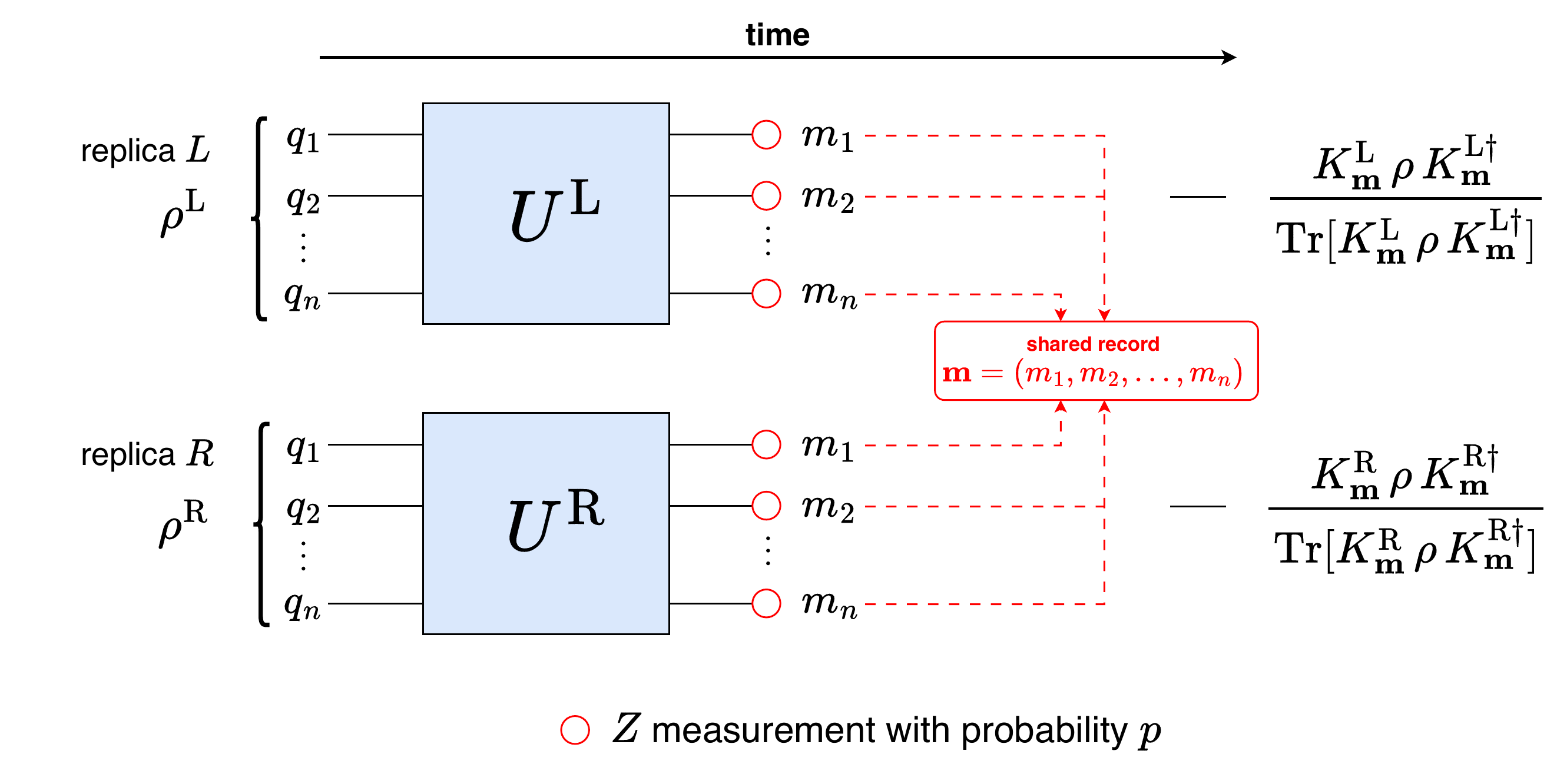} 
\end{center} 
\caption{
Schematic of a single time step of the same-record doubled evolution for an $n$-site system.
The initial doubled density matrix $\rho_0^D=\rho_0^L\otimes\rho_0^R$ is constructed from two identical replicas, labeled $L$ and $R$.
During the time step, each replica evolves under the corresponding unitary layer and is subsequently subjected to local $Z$ measurements, each performed with probability $p$.
The same measurement record $\boldsymbol{m}=(m_1,m_2,\ldots,m_n)$ is retained in both replicas.
}\label{Fig2-replica-n-site}
\end{figure*}

We formulate the circuit evolution in a doubled Hilbert space to use Eq.~(\ref{swap_technique}). We introduce two
identical replicas of the target circuit, labeled $L$ and $R$, as
illustrated in Fig.~\ref{Fig2-replica-n-site}. Their Hilbert spaces
are denoted by $\mathcal{H}^L$ and $\mathcal{H}^R$, and the doubled
Hilbert space is defined as
\begin{equation}
\mathcal{H}^D
=
\mathcal{H}^L\otimes\mathcal{H}^R.
\end{equation}
Each replica contains $n$ qubits; hence, the doubled system
contains $2n$ qubits.

We denote the density matrix on $\mathcal{H}^D$ at time $t$ by
$\rho^D(t)$. The two replicas are initially prepared in identical
states, so that the initial doubled state is
\begin{equation}
\rho_0^D
=
\rho_0^L\otimes\rho_0^R,
\qquad
\rho_0^L=\rho_0^R=\rho_0.
\end{equation}
The relation between the evolved doubled state $\rho^D(t)$ and the
purity will be established in Section~\ref{sec:purity-trajectory}.

The doubled-state evolution operator for a single time step is defined by
\begin{align}
\rho^{D}(t_{\tau+1}) &:= \mathcal{E}_{\Delta t}(\rho^{D}(t_{\tau})) \nonumber\\
&:= \frac{\sum_{\boldsymbol{m}} K_{\boldsymbol{m}}^D \rho^D(t_\tau) K_{\boldsymbol{m}}^{D\dagger}}{\mathrm{Tr}\left[\sum_{\boldsymbol{m}} K_{\boldsymbol{m}}^D \rho^D(t_\tau) K_{\boldsymbol{m}}^{D\dagger}\right]}.
\label{dKe}
\end{align}
In this expression, $\mathcal{E}_{\Delta t}$ represents the single-time-step ``operation'' and $K_{\boldsymbol{m}}^{D}$ is a doubled Kraus operator defined as
\begin{gather}
    K_{\boldsymbol{m}}^{D} = K_{\boldsymbol{m}}^{L} \otimes K_{\boldsymbol{m}}^{R}, \\
    K_{\boldsymbol{m}}^{L(R)} = \left[ \prod_{j} M_{m_{j}}^{L(R)} \right] U^{L(R)}, \\
    M_{m_{j}}^{L(R)} = 
    \begin{cases}
        \sqrt{1-p}\,I^{L(R)} & \text{for } m_j=0, \\
        \sqrt{p}\,P_{+,j}^{L(R)} & \text{for } m_j=1, \\
        \sqrt{p}\,P_{-,j}^{L(R)} & \text{for } m_j=-1.
    \end{cases}
\end{gather}
Here, $U^{L(R)}$ denotes the unitary layer on replica $L(R)$. 
For system size $n$, the odd- and even-bond layers, each composed of two-site unitary gates, are defined by
\begin{align}
    U_{\mathrm{o}}^{L(R)}
    &=
    \prod_{k=1}^{n/2}
    \exp\!\left[
        -i\frac{\pi}{4}
        \left(
            X_{2k-1}^{L(R)}X_{2k}^{L(R)}
            +
            Z_{2k-1}^{L(R)}Z_{2k}^{L(R)}
        \right)
    \right], \\
    U_{\mathrm{e}}^{L(R)}
    &=
    \prod_{k=1}^{n/2}
    \exp\!\left[
        -i\frac{\pi}{4}
        \left(
            X_{2k}^{L(R)}X_{2k+1}^{L(R)}
            +
            Z_{2k}^{L(R)}Z_{2k+1}^{L(R)}
        \right)
    \right].
\end{align}
Here, the site indices are taken modulo $n$ under periodic boundary conditions, such that
$X_{n+1}^{L(R)}\equiv X_{1}^{L(R)}$ and
$Z_{n+1}^{L(R)}\equiv Z_{1}^{L(R)}$. 
Let $\tau=1,2,\ldots$ label the discrete time steps, with the
odd-bond layer applied at the first step. The unitary layer at
step $\tau$ is
\begin{equation}
U_{\tau}^{L(R)}
=
\begin{cases}
U_{\mathrm{o}}^{L(R)}, & \tau \text{ odd},\\
U_{\mathrm{e}}^{L(R)}, & \tau \text{ even}.
\end{cases}
\end{equation}
Thus, the active bonds are shifted by one site from one time step to the next, producing the brickwork pattern shown in Fig.~\ref{Fig1-circuit-setup}.  
$P_{\pm,j}^{L(R)}=(I^{L(R)}\pm Z_j^{L(R)})/2$ are the projectors for an on-site $Z_j$ measurement, and $\boldsymbol{m}$ represents the measurement record pattern including no measurement for one time step given by
\begin{equation}
    \boldsymbol{m} := [m_{1}, m_{2}, \dots, m_{n}], \quad m_{j} \in \{0, \pm 1\}.
\end{equation} 
Note that we fix the same record pattern $\boldsymbol{m}$ for both systems since our target is to observe the replicated (copied) dynamics. 
This copy condition naturally induces a constraint of the Kraus-operator sum dynamics, namely, postselection. 
The postselection constraint breaks trace preservation; thus, in the operation $\mathcal{E}_{\Delta t}$, we incorporated the Born renormalization of the density matrix. Due to this renormalization, the one-time-step evolution becomes nonlinear. 

Moreover, from the properties of the Kraus operators, this evolution is summarized.  
If the two replicas are independent of each other, these operators in each system satisfy the completeness relation $\sum_{m_{j} \in \{0,\pm1\}} (M_{m_{j}}^{L(R)})^\dagger M_{m_{j}}^{L(R)} = I^{L(R)}$. When the two replicas evolve independently, their record indices can be summed independently, giving 
\begin{align}
&\sum_{a_j,b_j\in\{0,\pm1\}}
(M_{a_j}^{L\dagger}\otimes M_{b_j}^{R\dagger})
(M_{a_j}^{L}\otimes M_{b_j}^{R})
= I^L\otimes I^R. 
\end{align}
Such a situation gives a trace-preserving Kraus operator sum dynamics \cite{Kraus1971,Breuer_text}.
In contrast, if we consider the same-record constraint $a_j=b_j$ on the doubled system (i.e., retaining only terms with identical records in the two replicas), we only consider the restricted set of Kraus operators, $\{K_{\boldsymbol m}^L\otimes K_{\boldsymbol m}^R\}_{\boldsymbol m}$. Then, the set is in general ``not'' complete, 
\begin{align}
&\sum_{a_j\in\{0,\pm1\}}
(M_{a_j}^{L\dagger}\otimes M_{a_j}^{R\dagger})
(M_{a_j}^{L}\otimes M_{a_j}^{R})
\neq I^L\otimes I^R. 
\end{align}
Thus, because only the Kraus operators in the limiting set are retained, the one-time-step dynamics $\mathcal{E}_{\Delta t}$ requires the state-dependent normalization factor in Eq.~(\ref{dKe}). Consequently, $\mathcal{E}_{\Delta t}$ defines a nonlinear map rather than a linear quantum channel.

Together, the operation $\mathcal{E}_{\Delta t}$ describes one discrete time step of unitary evolution followed by projective measurements. This definition allows us to describe the discrete-time evolution of a density matrix in a hybrid quantum circuit, which incorporates both unitary gates and projective measurements.

We next describe time evolutions by $\mathcal{E}_{\Delta t}$.
Using the normalized nonlinear Kraus evolution, the time evolution over $\alpha$ steps from an initial state $\rho^D_0\equiv \rho_0^L \otimes \rho_0^R$ is given by:
\begin{equation}
\rho_{0}^D \xrightarrow{\mathcal{E}_{\Delta t}} \rho^D(t_{1}) \xrightarrow{\mathcal{E}_{\Delta t}} \rho^D(t_{2}) \xrightarrow{\mathcal{E}_{\Delta t}} \cdots \xrightarrow{\mathcal{E}_{\Delta t}} \rho^D(t_{\alpha}).
\end{equation}
The time-evolved state can be written as
\begin{equation}
\overbrace{\mathcal{E}_{\Delta t} \circ \cdots \circ \mathcal{E}_{\Delta t}}^{\alpha} [\rho_0^D] := \sum_{c} \frac{\tilde{K}_c^D \rho_0^D \tilde{K}_c^{D\dagger}}{\mathrm{Tr}\left[ \sum_{c'} \tilde{K}_{c'}^D \rho_0^D \tilde{K}_{c'}^{D\dagger}\right]}.
\label{Non_linear_time_evolution}
\end{equation}
Here the label $c$ is a trajectory corresponding to the complete measurement record over $\alpha$ steps,   
$c=(\boldsymbol{m}^{(1)},\boldsymbol{m}^{(2)},\ldots,\boldsymbol{m}^{(\alpha)})$, where $\boldsymbol{m}^{(t)}=(m_1^{(t)},m_2^{(t)},\ldots,m_n^{(t)})$ contains the outcomes at all $n$ sites in time step $t$. $\tilde{K}_c^D$ is an accumulated Kraus operator given by
\begin{align}
\tilde{K}_c^D &= \tilde{K}_c^L \otimes \tilde{K}_c^R,
\end{align}
\begin{equation}
\tilde K_c^{L(R)}:=K_{\boldsymbol m^{(\alpha)}}^{L(R)}\cdots K_{\boldsymbol m^{(2)}}^{L(R)}K_{\boldsymbol m^{(1)}}^{L(R)}.
\end{equation}

Then, we further describe the dynamics by individual trajectory (unnormalized) states denoted by $\tilde{\rho}_c^{L(R)}:=\tilde K_c^{L(R)}\rho_0^{L(R)}\tilde K_c^{L(R)\dagger}$. It is written as
\begin{align}
\rho^{D}(T)&=\sum_{c} \frac{\tilde{K}_c^D \rho_0^D \tilde{K}_c^{D\dagger}}{\mathrm{Tr}\left[ \sum_c \tilde{K}_c^D \rho_0^D \tilde{K}_c^{D\dagger} \right]}\nonumber\\
&= \sum_{c} \frac{\tilde{\rho}_c^{L} \otimes \tilde{\rho}_c^{R}}{\mathrm{Tr}\left[ \sum_c (\tilde{\rho}_c^{L} \otimes \tilde{\rho}_c^{R}) \right]}
=\sum_{c} \frac{\tilde{\rho}_c^{L} \otimes \tilde{\rho}_c^{R}}{\sum_{c'} p_{c'}^2},
\end{align}
where $p_c:=\mathrm{Tr}[\tilde{\rho}_c^{L}]=\mathrm{Tr}[\tilde{\rho}_c^{R}]$ is the Born probability of the complete trajectory $c$. 

The above form can be expressed in terms of the renormalized individual trajectory state $\rho_c^{L(R)}:=\tilde{\rho}_c^{L(R)}/p_c$. 
It is
\begin{align}
\rho^{D}(T)=\sum_{c} \frac{\tilde{\rho}_c^{L} \otimes \tilde{\rho}_c^{R}}{\mathrm{Tr}\left[ \sum_c (\tilde{\rho}_c^{L} \otimes \tilde{\rho}_c^{R}) \right]}
= \sum_{c:p_c>0} \tilde{p}_c \rho_c^L \otimes \rho_c^R.
\label{trajectory_resolved_double_density_mat}
\end{align}
Here, $\rho_c^{L(R)}$ is defined only for $p_c>0$, and the trajectory distribution is $\tilde{p}_c=p_c^2/\sum_{c'}p_{c'}^2$. 
Thus, the normalized same-record doubled evolution generates the squared-Born ensemble rather than the Born distribution $p_c$.

In summary, constraining the two replicas to retain the same measurement
record restricts the doubled Kraus sum to operators of the form
$K_{\boldsymbol m}^{L}\otimes K_{\boldsymbol m}^{R}$.
Because the restricted Kraus set is not complete, the corresponding map is not trace preserving. Restoring the unit trace of the doubled state therefore requires state-dependent normalization. The state-dependent normalization makes the deterministic evolution nonlinear. After $\alpha$ steps, the normalized doubled state can be
decomposed into normalized same-record trajectory pairs
${\rho}_c^L\otimes{\rho}_c^R$ with weights
$\tilde{p}_c=p_c^2/\sum_{c'}p_{c'}^2$. The squared weight arises because
each replica contributes to the same trajectory probability $p_c$, so that
the trace of the doubled trajectory contribution is $p_c^2$. Generally, for $q$ replicas sharing the same measurement record, the trajectory weight becomes proportional to $p_c^q$.
Increasing the copy number therefore enhances the relative weight of trajectories with larger Born probabilities. 
Thus, although the evolution deterministically sums over all measurement records without trajectory sampling, it represents the squared-Born ensemble rather than the conventional Born-rule ensemble. In the next subsection, we show how the purity of this ensemble is obtained as a swap
expectation value in the doubled Hilbert space.

\subsection{Purity and its trajectory interpretation\label{sec:purity-trajectory}}
We now connect the doubled-state evolution derived above to the purity, which we use as a diagnostic of purification dynamics. 
For a normalized density matrix $\rho$, 
the purity is defined by
\begin{equation}
\mathcal{P}(\rho)=\operatorname{Tr}\rho^2,
\end{equation}
and satisfies $2^{-n}\leq \mathcal{P}(\rho)\leq 1$.
The lower bound is attained by the maximally mixed state, whereas the upper bound corresponds to a pure state.
The two-copy construction used here is the $q=2$ case of the standard replica method for the R\'{e}nyi moments \cite{CC2004}.
Note that the same-record Kraus evolution is linear except for the normalization in Eq.~(\ref{dKe}).
Applying this identity to the doubled state in Eq.~(\ref{trajectory_resolved_double_density_mat}), we obtain
\begin{align}
\mathcal{P}_{D}(T)
&:= \operatorname{Tr}\!\left[X\rho^{D}(T)\right]\nonumber\\
&=\sum_{c:p_c>0}
\tilde{p}_c\,
\operatorname{Tr}\left[X({\rho}_c\otimes{\rho}_c)\right]=\sum_{c:p_c>0}\tilde{p}_c\,
\operatorname{Tr}{\rho}_c^{\,2}.
\label{eq:doubled_purity_reweighted}
\end{align}
Therefore, the purity obtained from the deterministic nonlinear doubled-state
evolution is exactly equal to the trajectory purity averaged over the
squared-Born distribution 
$\tilde{p}_c=\frac{p_c^2}{\sum_{c'}p_{c'}^2}$.

This result should be distinguished from the conventional Born-rule average mentioned in the previous subsection,
\begin{equation}
\langle\mathcal{P}\rangle_{p_c}
=\sum_c p_c\,\operatorname{Tr}{\rho}_c^{\,2}.
\end{equation}
In $\langle\mathcal{P}\rangle_{p_c}$ and $\mathcal{P}_{D}(T)$, the individual trajectory purity is the same in both cases; only the
statistical weight changes from $p_c$ to $\tilde{p}_c=p_c^2/\sum_{c'}p_{c'}^2$. 
The deterministic doubled-state evolution
thus does not reproduce the conventional trajectory ensemble; instead, it selects a precisely defined reweighted ensemble in which trajectories with larger Born probabilities are further enhanced.

Eq.~(\ref{eq:doubled_purity_reweighted}) provides two equivalent ways
to evaluate $\mathcal{P}_{D}(T)$: deterministic nonlinear Kraus evolution
of the doubled state and squared-Born-weighted averaging of
``single-system'' trajectory purities. 
This trajectory-based representation is formally analogous to
self-normalized importance sampling, with Born-rule trajectories used as
proposal samples and $p_c$ providing the additional reweighting factor.

\section{Study of a minimal model}\label{small_system}
In this section, we analyze the smallest circuit for which the nonlinear deterministic formulation can be enumerated exactly. The circuit employs a simplified unitary gate containing only an $XX$ interaction, whose precise definition is given in Section \ref{minimal_model}. 
We consider a two-site circuit evolved for two time steps and also check the correspondence between the nonlinear deterministic evolution and the squared-Born trajectory ensemble. By classifying the trajectories according to the number and temporal arrangement of measurements, we analytically calculate their Born probabilities and trajectory purities. 
This allows us to identify which trajectory classes are enhanced or suppressed by the reweighting and to clarify how the nonlinear normalization changes the resulting purification behavior. 
The exact results obtained here also provide a benchmark and microscopic interpretation for the finite-size numerical calculations discussed in Section~\ref{numerical_result}.

\subsection{Minimal Model\label{minimal_model}}

\begin{figure}[t]
\begin{center} 
\vspace{0.5cm}
\includegraphics[width=11cm]{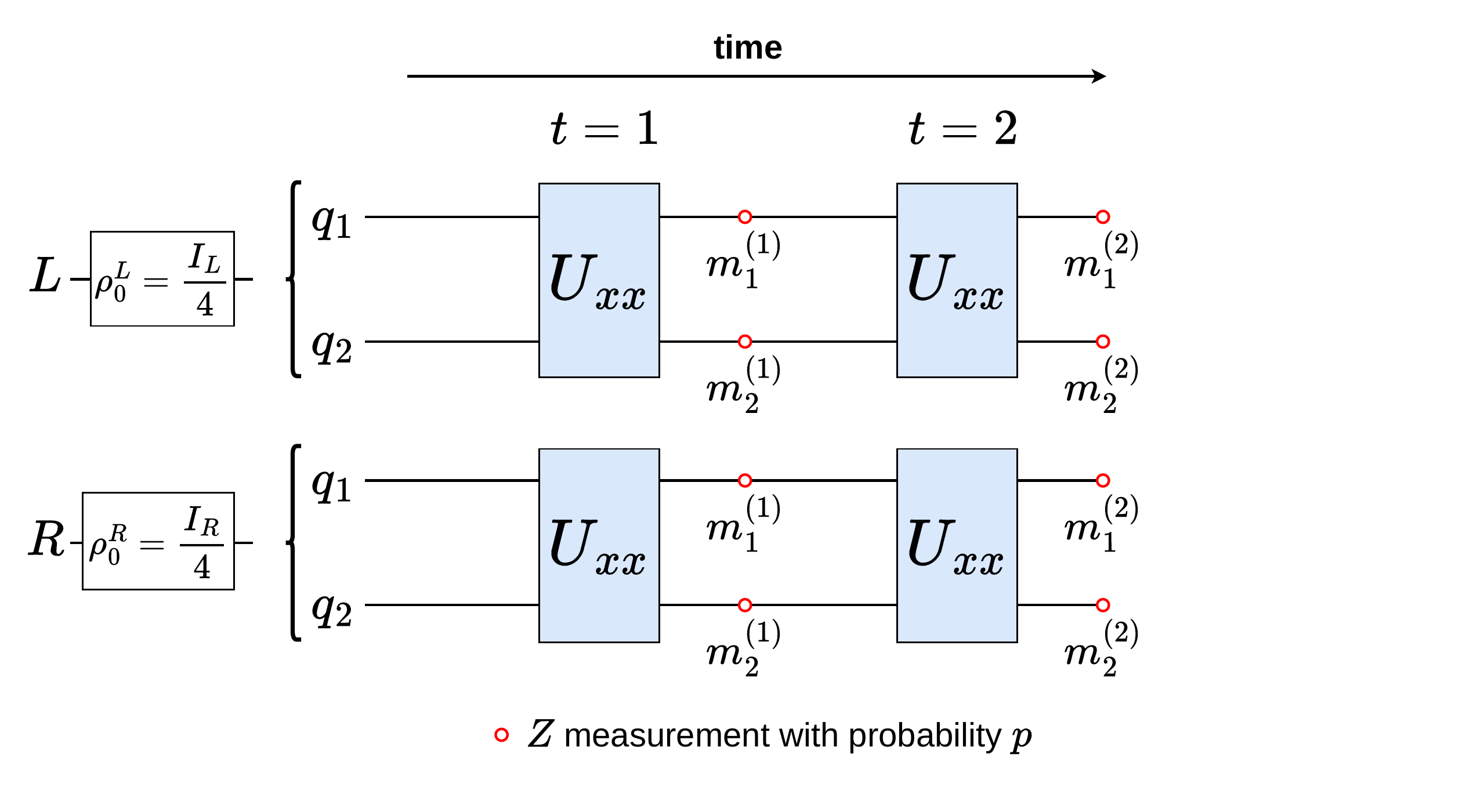} 
\end{center} 
\caption{
Schematic of the two-site, two-time-step same-record doubled evolution used in the minimal model.
The doubled initial density matrix $\rho_0^D=\rho_0^L\otimes\rho_0^R$ is constructed from two identical replicas, labeled $L$ and $R$.
At each time step, both replicas evolve under the two-site unitary gate $U_{XX}$ and are subsequently subjected to local $Z$ measurements, each performed with probability $p$.
The same measurement record
$\boldsymbol{m}^{(t)}=(m_1^{(t)},m_2^{(t)})$
is retained in both replicas at each time step $t=1,2$.
}
\label{Fig3-replica-two-site}
\end{figure}

We consider a system with $n=2$ evolved for two time steps, as shown
in Fig.~\ref{Fig3-replica-two-site}. The two replicas, labeled $L$ and
$R$, form a doubled system containing four qubits. The corresponding
doubled Hilbert space has dimension $2^{2\times2}=16$.
We set the initial state to be the maximally mixed state 
$\rho_0^D \equiv
\rho_0^L \otimes \rho_0^R
=\frac{1}{4}I_{L} \otimes \frac{1}{4}I_{R}
=\frac{1}{16}I_{LR}$. For this simplified circuit, the $XX$-only unitary layer acting on each replica is
$U^{L(R)}_{XX} = \exp\!\left[-i\frac{\pi}{4}(X_1 X_2)\right]$. For the two-site model in this section, each unitary layer contains
only a single two-site gate. In this setting, the $XX$-only gate
$U_{XX}=\exp[-i(\pi/4)X_1X_2]$ and the $XX+ZZ$ gate
$U_{XX+ZZ}=\exp[-i(\pi/4)(X_1X_2+Z_1Z_2)]$ produce the same purity
dynamics. A detailed demonstration of this equivalence is given in
Appendix~\ref{app:unitary-equivalence}. After each unitary layer, every qubit is independently measured in the $Z$ basis with probability $p$ and left unmeasured with probability $1-p$; that is, there are four space-time measurement locations. 
Since each location is labeled by $m_j=0,+1,-1$, corresponding to no measurement, $Z=+1$ and $Z=-1$, respectively, there are a total of $3^4=81$ trajectories. The groups of the trajectories are shown in Table~\ref{tab:two_site_records}. 
In the grouping, the trajectories with two measurements must be split according to whether the measurements occur in the same layer or in different layers, because the intervening unitary changes the conditional purity. Specifically, the purity reaches 1 when two measurements occur in the same layer, as well as in all cases with more than two measurements.

\subsection{Analytical estimation of two-step evolution}
The unnormalized doubled density matrix $\tilde{\rho}^{D,(2)}$ after the second time step is
obtained by summing over all $9\times9=81$ trajectories:
\begin{equation}
\tilde{\rho}^{D,(2)}
=
\sum_{c=1}^{81}\tilde{\rho}_c^D.
\end{equation}
Each term $\tilde{\rho}_c^D$ is expressed as 
\begin{equation}
\tilde{\rho}_c^D = W_c (O_c^L \otimes O_c^R)\, \frac{1}{2^4}I_{LR}\, (O_c^{L\dagger} \otimes O_c^{R\dagger}).
\end{equation}
Here $W_c$ denotes the scalar prefactor arising from the probabilities
of applying or not applying measurements and $O_c^{L(R)}$ is a circuit operation where an example of $O_c^{L(R)}$ is $(P_{-,1}^{L(R)} P_{+,2}^{L(R)}) U^{L(R)}_{XX} (P_{-,1}^{L(R)} P_{-,2}^{L(R)}) U^{L(R)}_{XX}$, which encodes the state evolution over two steps.

The normalized density matrix $\rho_c^{D,(2)}$ is obtained by dividing by the total trace:
\begin{equation}
\rho_c^{D,(2)} = \frac{\tilde{\rho}_c^{D,(2)}}{\Tr(\tilde{\rho}_c^{D,(2)})} = \frac{ \tilde{\rho}_c^D}{Z_c},
\end{equation}
where $Z_c=\Tr(\tilde{\rho}_c^{D,(2)})$ is the full trajectory weight
including the conditional Born probability of the measurement outcomes.

From the unnormalized state $\tilde{\rho}_c^D$, 
the ``unnormalized'' purity contribution $\tilde{\mathcal{P}}_c$ (computed via the SWAP trick $\Tr(X(A \otimes B)) = \Tr(AB)$) and $Z_c$ for each trajectory are given by
\begin{align}
\tilde{\mathcal{P}}_c &= W_c\,\kappa_c, \qquad
\kappa_c := \frac{1}{16} \Tr\!\left[(O_c O^\dagger_c)^2\right], \\\nonumber
Z_c &= \frac{W_c}{16} \bigl(\Tr(O^L_c O^{L\dagger}_c)\bigr)\bigl(\Tr(O^R_c O^{R\dagger}_c)\bigr) \\
&= \frac{W_c}{16} \bigl(\Tr(O_c O^\dagger_c)\bigr)^2.
\end{align}
Among the 81 formally enumerated records, 73 have nonzero weight $W_c$ for $0<p<1$ and are classified into six classes, $\mathcal{G}_1,\ldots,\mathcal{G}_6$.
The remaining eight records are forbidden by parity conservation and have zero weight.
For the nonzero-weight records, the circuit factor $\kappa_c$ takes one of five values: $\kappa_0 = 1/4$, $\kappa_1 = 1/8$, $\kappa_2 = 1/16$, $\kappa_3 = 1/32$, and $\kappa_4 = 1/64$.
The classes are labeled by their measurement patterns; $\mathcal{G}_5$ and $\mathcal{G}_6$ share the value $\kappa_4$.
The details of each trajectory class shown in Table~\ref{tab:two_site_records} are given below.
\begin{table}[t]
\begin{ruledtabular}
\begin{tabular}{lccc}
{Group:  $\mathcal{G}_i$} & {$\#$} & {$p_c$} & {$\mathcal P_c$}\\
{No measurements $ \mathcal{G}_1$} & {$1$} & {$(1-p)^4$} & {$1/4$}\\
{One measurement $ \mathcal{G}_2$} & {$8$} & {$(p/2)(1-p)^3$} & {$1/2$}\\
{Two, same layer $ \mathcal{G}_3$} & {$8$} & {$(p/2)^2(1-p)^2$} & {$1$}\\
{Two, split layers $ \mathcal{G}_4$} & {$16$} & {$(p/2)^2(1-p)^2$} & {$1/2$}\\
{Three measurements $ \mathcal{G}_5$} & {$32$} & {$(p/2)^3(1-p)$} & {$1$}\\
{Four measurements (parity allowed) $\mathcal{G}_6$} & {$8$} & {$p^4/8$} & {$1$}\\
{Four measurements (parity forbidden)} & {$8$} & {$0$} & {---}
\end{tabular}
\end{ruledtabular}
\caption{Classification of the 81 formally enumerated trajectories arising in the two-site, two-step time evolution.
For $0<p<1$, 73 nonzero-weight records form six classes, $\mathcal{G}_1,\ldots,\mathcal{G}_6$.
The remaining eight four-measurement records violate the conserved $Z_1Z_2$-parity condition between the two time layers and have zero weight.
$\#$ denotes the number of trajectories in each class. $\mathcal{G}_i$ denotes the trajectory-group label. Trajectories in the same group have the same probability $p_c$
and trajectory purity $\mathcal{P}_c = \tilde{\mathcal{P}}_c / Z_c$, obtained by dividing the unnormalized purity contribution $\tilde{\mathcal{P}}_c$ by the trajectory weight $Z_c$.
The probability $p_c$ includes
both the probability of attempting each measurement and the conditional
probability of its outcome.}
\label{tab:two_site_records}
\end{table}

\subsubsection{Group~$\mathcal{G}_1$: No measurements (1 term)}
This group contains the trajectory with no measurements. 
The weight is $W = (1-p)^8$.
Since $OO^\dagger = (IU_{XX}IU_{XX})(IU_{XX}^{\dagger}IU_{XX}^{\dagger}) = I$, one obtains $\Tr(OO^\dagger) = \Tr((OO^\dagger)^2) = 4$; 
$\tilde{\mathcal{P}}$ and $Z$ are
\begin{align}
\tilde{\mathcal{P}}_{\mathcal{G}_{1}} &= (1-p)^8 \kappa_0, \:\:
Z_{\mathcal{G}_{1}} = (1-p)^8.
\end{align}

\subsubsection{Group~$\mathcal{G}_2$: One measurement in total (8 terms)}
The second group consists of trajectories with exactly one measurement among the four space-time locations. 
The scalar prefactor arising from the measurement-occurrence probabilities in the doubled evolution is $W = p^2(1-p)^6$.
Let $j \in \{1,2\}$ denote the measured site.
When the measurement occurs at the first step, $O = IU_{XX} P_{\pm,j} U_{XX} = U_{XX} P_{\pm,j} U_{XX}$.
When the measurement occurs at the second step, $O = P_{\pm,j} U_{XX} I U_{XX} = P_{\pm,j} U_{XX}^2$.
In both cases, the cyclicity of the trace eliminates the unitary dependence.
Each term gives $\Tr(OO^\dagger) = \Tr((OO^\dagger)^2) = 2$.
Summing over all 8 trajectories yields
\begin{align}
    \tilde{\mathcal{P}}_{\mathcal{G}_{2}} &= 8\, p^2(1-p)^6\, \kappa_1,\;\; Z_{\mathcal{G}_{2}} = 2\, p^2(1-p)^6.
\end{align}

\subsubsection{Two measurements in total (24 terms)}
This group consists of trajectories with exactly two measurements among the four space-time locations. 
The scalar prefactor arising from the measurement-occurrence probabilities in the doubled evolution is $W=p^4(1-p)^4$. 
Unlike the previous groups, the resulting trajectory purity depends on the temporal arrangement of the two measurements. 
We therefore divide this group into two subgroups. Subgroup $\mathcal{G}_3$ consists of trajectories in which both measurements occur in the same time layer. Subgroup $\mathcal{G}_4$ consists of trajectories in which one measurement occurs in each time step.\\

\noindent {\it a. Group $\mathcal{G}_3$ Two measurements in the same layer:} First, we consider two measurements at the first step only (4 terms).
The operator is $O = I\, U_{XX}\, P_{\nu, i}\, P_{\mu, j}\, U_{XX}$ with $i \neq j$.
One obtains
\begin{align}
\Tr(OO^\dagger) &= \Tr(P_{\nu, i}\, P_{\mu, j}) \nonumber\\  
&= \Tr\!\left(\frac{I + \nu Z_{i}}{2}\,\frac{I + \mu Z_{j}}{2}\right) = 1, \\  
\Tr\!\left[(OO^\dagger)^2\right] &= \Tr(P_{\nu, i}\, P_{\mu, j}\, P_{\nu, i}\, P_{\mu, j})= 1.
\end{align}
The contribution is $4 \times (W/16) \times 1 = 4\, W\, \kappa_2$.

Second, we consider two measurements at the second step only (4 terms).
The operator is $O = P_{\nu, i}\, P_{\mu, j}\, U_{XX}\, I\, U_{XX}$.
Repeating the calculation for the case in which the two measurements occur only at the first step, we obtain the same contribution: $4 \times (W/16) \times 1 = 4\, W\, \kappa_2$.

Summing over all subclasses gives
\begin{align}
    \nonumber \tilde{\mathcal{P}}_{\mathcal{G}_{3}} &= 8p^4(1-p)^4\,\kappa_2, \:\:
    Z_{\mathcal{G}_{3}} = \frac{1}{2}\, p^4(1-p)^4.
\end{align}

\noindent{\it b. Group $\mathcal{G}_4$ One measurement at each step (16 terms)}: The operator takes the form $O = P_{\nu, i}\, U_{XX}\, P_{\mu, j}\, U_{XX}$, where $\nu, \mu \in \{+1,-1\}$ denote the measurement outcomes and $i, j$ denote the measured sites.
Using $U_{XX} P_{\mu,j} U_{XX}^\dagger = (I - \mu\, Y_j X_{j+1})/2$, one obtains
\begin{align}
\Tr(OO^\dagger) &= \Tr\!\left(\frac{I + \nu Z_{i}}{2}\,\frac{I - \mu\, Y_{j} X_{j+1}}{2}\right) = 1, \\
\Tr\!\left[(OO^\dagger)^2\right] &= \Tr\!\left[\left(\frac{I + \nu Z_{i}}{2}\,\frac{I - \mu\, Y_{j} X_{j+1}}{2}\right)^{\!2}\right] = \frac{1}{2}.
\end{align} 
The results are
\begin{align}
\tilde{\mathcal{P}}_{\mathcal{G}_{4}} &= 16 p^4(1-p)^4 \kappa_3, \:\:
Z_{\mathcal{G}_{4}} = p^4(1-p)^4.
\end{align}

\subsubsection{Group~$\mathcal{G}_5$: Three measurements in total (32 terms)}
The scalar prefactor arising from the measurement-occurrence probabilities in the doubled evolution is $W=p^6(1-p)^2$. 
This follows because a single-replica record contains three measured space-time locations and one unmeasured location, giving $p^3(1-p)$, 
and the same record is imposed on the two replicas. 
Depending on whether the first or the second time layer contains the two measurements, this group is divided into two subclasses.\\

\noindent{\it a. Two measurements at the first step and one at the second (16 terms):} 
The operator is $O = P_{\alpha,j}\, U_{XX}\, P_{\nu, 1}\, P_{\mu, 2}\, U_{XX}$, where $\alpha, \nu, \mu \in \{+1,-1\}$.
One obtains
\begin{align}
    \nonumber \Tr(OO^\dagger) &= \Tr\!\left(\frac{I + \alpha Z_{j}}{2}\,\frac{(I+\nu Y_1X_2)
  (I+\mu X_1Y_2)}{4}\right) \\
    &= \frac{1}{2}, \\
    \Tr\!\left[(OO^\dagger)^2\right] &= \bigl(\Tr(OO^\dagger)\bigr)^2 = \frac{1}{4}.
\end{align}
The contribution is $16 \times (W/16) \times (1/4) = 16\, W\, \kappa_4$.\\

\noindent{\it b. One measurement at the first step and two at the second (16 terms):} The operator is $O = P_{\nu, 1}\, P_{\mu, 2}\, U_{XX}\, P_{\alpha,j}\, U_{XX}$.
Repeating the preceding calculation for this subclass, we obtain the same contribution: $16 \times (W/16) \times (1/4) = 16\,W\,\kappa_4$.
The group totals are
\begin{align}
\tilde{\mathcal{P}}_{\mathcal{G}_{5}} &= 32\, p^6(1-p)^2\, \kappa_4, \:\:
Z_{\mathcal{G}_{5}} =  \frac{1}{2}\, p^6(1-p)^2.
\end{align}

\subsubsection{Four measurements: Group~$\mathcal{G}_6$ (8 nonzero-weight terms) and 8 forbidden records}
The four-measurement sector contains 16 formally enumerated records. The measurement-occurrence prefactor is $W = p^8$. The operator is \mbox{$O = P_{\nu, 1}\, P_{\mu, 2}\, U_{XX}\, P_{\alpha,1}\, P_{\beta,2}\, U_{XX}$}.
One obtains
\begin{align}
\nonumber \Tr(OO^\dagger) &= \Tr\!\left(P_{\nu, 1}\, P_{\mu, 2}\, U_{XX}\, P_{\alpha, 1}\, P_{\beta, 2}\, U_{XX}^\dagger\right) \\
    &= \frac{1 + \alpha\beta\mu\nu}{4}, \\
    \Tr\!\left[(OO^\dagger)^2\right] &= \left(\frac{1 + \alpha\beta\mu\nu}{4}\right)^{\!2}.
\end{align}
Note that the unitary $U^{L(R)}_{XX}$ preserves the $Z_1Z_2$ parity. 
Therefore, a four-measurement record has a nonzero Born probability only when the products of the two measurement outcomes are identical in the two time layers, $\alpha\beta=\mu\nu$. 
The eight records violating this condition are formally included in the enumeration but have exactly zero trajectory weight.
Then, only terms with parity $\alpha\beta\mu\nu = +1$ give a nonzero contribution. There are 8 such terms, each contributing $(W/16) \times (1/4)$.
$\tilde{\mathcal{P}}$ and $Z$ of the group are
\begin{align}
\tilde{\mathcal{P}}_{\mathcal{G}_{6}} &= 8\, p^8\, \kappa_4, \:\: Z_{\mathcal{G}_{6}} = \frac{1}{8}\, p^8.
\end{align}

\subsubsection{Overall Result}

 The total unnormalized purity $\tilde{\mathcal{P}}_{\text{total}}$ and the total normalization factor $Z_{\text{total}}$ are obtained by summing the contributions from all six nonzero-weight classes:
\begin{align}
    \tilde{\mathcal{P}}_{\text{total}} &=
    (1-p)^8\, \kappa_0
    + 8\, p^2(1-p)^6\, \kappa_1
    + 8\, p^4(1-p)^4\, \kappa_2 \notag \\
    &\quad + 16\, p^4(1-p)^4\, \kappa_3 \notag \\
    &\quad + \bigl(32\, p^6(1-p)^2 + 8\, p^8\bigr)\, \kappa_4, \\[6pt]
    Z_{\text{total}} &=
    (1-p)^8
    + 2\, p^2(1-p)^6
    + \frac{1}{2}\, p^4(1-p)^4 \notag \\
    &\quad + p^4(1-p)^4
    + \frac{1}{2}\, p^6(1-p)^2
    + \frac{1}{8}\, p^8.
\label{Z_distribution}
\end{align}
The contributions from $\mathcal{G}_5$ and $\mathcal{G}_6$ share the same circuit factor $\kappa_4$ and are therefore combined in the final term.
The purity averaged over the squared-Born ensemble is then given by
\begin{equation}
    \left\langle \mathcal{P} \right\rangle_{\tilde{p}}
    = \frac{\tilde{\mathcal{P}}_{\text{total}}}{Z_{\text{total}}}.
\end{equation}

\subsection{Verification of minimal model}
\begin{figure}[t]
\centering
\includegraphics[scale=0.8]{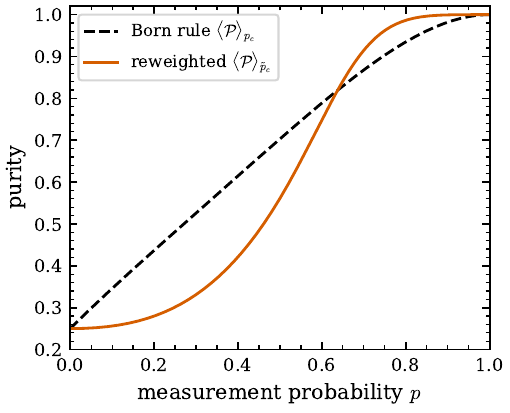}
\caption{The $p$-dependence of purities.
The dashed black curve is the Born-rule average
$\langle\mathcal{P}\rangle_{p_c}$, whereas the solid orange curve is the
squared-Born average $\langle\mathcal{P}\rangle_{\tilde{p}_c}$ generated by
the same-record doubled evolution. Both curves are evaluated from the 81
trajectory records classified in Table~\ref{tab:two_site_records}, without
any sampling.}
\label{Fig4-two-step-ensemble-comparison}
\end{figure}

We now use the minimal model developed above to compare the purity under Born and squared-Born weighting. 
The Born-rule average
$\left\langle \mathcal{P}\right\rangle_{p_c}$
and the squared-Born average
$\left\langle \mathcal{P}\right\rangle_{\tilde{p}_c}$
are shown as the dashed and solid lines, respectively, in
Fig.~\ref{Fig4-two-step-ensemble-comparison}.
By the trajectory classes in Table~\ref{tab:two_site_records}, we can directly calculate the purity by the Born distribution $p_c$. 

The
squared-Born average $\langle\mathcal{P}\rangle_{\tilde{p}_c}$ rises rapidly around $p=0.6$.
The two quantities have the same limiting values:
$\mathcal{P}=1/4$ at $p=0$, where the no-measurement record is the
only record with nonzero probability, and $\mathcal{P}=1$ at $p=1$,
where all records with nonzero probability produce pure states.

At intermediate values of $p$, however, the two averages differ.
For small and intermediate measurement probabilities, squaring the
trajectory weights further emphasizes the relatively probable
low-purity records. Consequently, the squared-Born purity lies below
the Born-rule result.
At larger $p$, high-purity, measurement-rich records become dominant,
causing the squared-Born curve to rise more rapidly and eventually
exceed the Born-rule curve.
Thus, replacing $p_c$ with $\tilde{p}_c$ changes which trajectories
dominate the average and sharpens the purity crossover.
For this two-site, two-step system, the observed behavior is a
finite-size crossover rather than a phase transition.

In summary of this section, the minimal model demonstrates that the purity obtained from the normalized same-record doubled evolution agrees exactly with the trajectory-averaged purity under squared-Born weighting. The squared-Born reweighting also changes which trajectory classes dominate the purity. The effect of replacing $p_c$ by $p_c^2$ is expected to become increasingly pronounced as the space-time volume of the circuit grows because complete trajectory probabilities accumulate multiplicatively over many measurement locations. We therefore expect the size-dependent purification crossover to become sharper in larger systems.

\section{Numerical results of Born-rule weighting}
\label{sec:born-numerics}
\begin{figure}[t]
\centering
\includegraphics[scale=0.8]{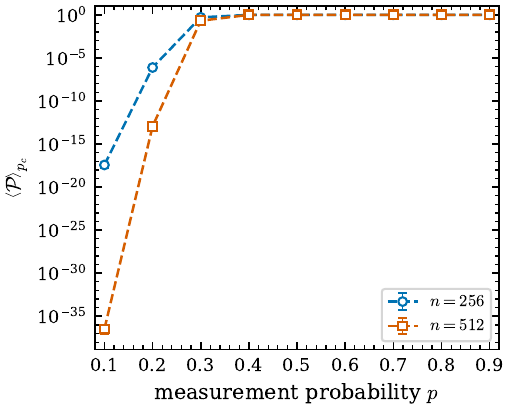}
\caption{Born-rule average trajectory purity $\left\langle\mathcal{P}\right\rangle_{p_c}$ as a function of the measurement probability $p$ for the brickwork $XX+ZZ$ circuit, starting from the maximally mixed state.
Blue circles and orange squares show $n=256,512$ at $t=4n$.
Each point averages $\mathcal{O}(10^2)$ trajectories, and error bars indicate one standard error.
The vertical axis is logarithmic, and lines connect the sampled points as guides to the eye.
At low $p$, the purity decreases strongly with increasing size; for the sampled values around $p=0.3$, all trajectories have reached unit purity.}
\label{Fig5-born-purity-large}
\end{figure}

We first show the purification behavior under the conventional Born rule for comparison with the deterministic nonlinear Kraus dynamics discussed in the next section.
We simulate the brickwork $XX+ZZ$ circuit of Section~\ref{explain-circuit-set-up}, starting from the maximally mixed state, using the stabilizer algorithm~\cite{gottesman1998heisenbergrepresentationquantumcomputers,aaronson_gotttesman_hysRevA.70.052328}.
For each measurement probability $p$, we sample $\mathcal{O}(10^2)$ trajectories according to their Born probabilities and evaluate the averaged purity
\begin{equation} \left\langle\mathcal{P}\right\rangle_{p_c}(t)
    =\sum_c p_c(t)\operatorname{Tr}\!\left[\rho_c(t)^2\right],
\end{equation}
where $\rho_c(t)$ is the normalized trajectory state defined in Eq.~(\ref{eq:conventional-normalized-state}).
For the numerical results below, we use $t=4n$, a time proportional to system size that is long enough for the purification diagnostics to saturate within the finite-size systems studied.
This follows the $t=4n$ convention of previous work~\cite{Gullans2020}. 
Figure~\ref{Fig5-born-purity-large} shows the average purity for $n=256$ and $512$. The purity is strongly suppressed with increasing system size $n$ at low measurement probabilities and rises toward unity as $p$ increases.
The larger system retains a lower purity for $p<0.3$, but the purity reaches unity for both system sizes around $p=0.3$.
The analysis of the $p$- and $n$-dependence of the purity at $t=4n$ provides a numerical signature consistent with a purification phase transition.

\begin{figure}[t]
\centering
\includegraphics[scale=0.8]{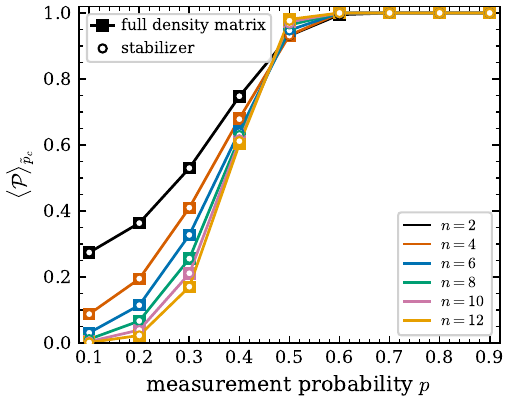}
\caption{
Squared-Born-weighted average trajectory purity $\left\langle\mathcal{P}\right\rangle_{\tilde{p}_c}$ after $4n$ time steps as a function of the measurement probability $p$ for system sizes $n=2,4,6,8,10,12$.
The doubled-state calculations involve twice as many sites, $2n=4,8,12,16,20,24$.
Lines and squares show results from the deterministic doubled-state evolution; open circles show results from stabilizer simulations with the squared-Born weighting $\tilde{p}_c$.
The two methods agree within numerical accuracy over the investigated
range of $p$.
The rise in purity becomes sharper with increasing $n$, a trend suggestive of a purification phase transition.}
\label{Fig6-deterministic-density-mat-simulation}
\end{figure}

\section{Numerical demonstration of nonlinear deterministic dynamics}\label{numerical_result}
We investigate the purification behavior generated by the deterministic nonlinear doubled-state dynamics.
We numerically iterate Eq.~(\ref{dKe}) to obtain $
\rho^D(t)$ at $t=4n$ and evaluate the SWAP expectation value
\begin{equation}
\mathcal P_D(t)=\operatorname{Tr}[X\rho^D(t)]
=\langle\mathcal P\rangle_{\tilde p_c}(t).    
\end{equation}
We use $\mathcal P_D(t)$ to denote the purity evaluated directly
from the deterministic doubled-state evolution.
The equivalent notation $\langle\mathcal P\rangle_{\tilde p_c}(t)$ denotes
the squared-Born-weighted trajectory average.
We study system sizes $n=2,4,6,8,10,12$, corresponding to $2n=4,8,12,16,20,24$ sites in the doubled-state calculations.
To independently verify the deterministic doubled-state results, we further evaluate $\langle\mathcal P\rangle_{\tilde p_c}(t)$ using reweighted stabilizer simulations.
We sample each trajectory $c$ with its Born probability $p_c$ and assign it an additional weight $p_c$. Using these weights, we compute the weighted mean of the sampled purities to obtain the self-normalized squared-Born estimator derived in Appendix~\ref{app:reweighting}.
We use $\mathcal{O}(10^4)$ samples at the same system sizes and evolution time as in the doubled-state calculations. Figure~\ref{Fig6-deterministic-density-mat-simulation} compares the deterministic doubled-state results (lines and squares) with the reweighted stabilizer results (open circles) as a function of the measurement probability $p$.
Remarkably, the two methods exhibit excellent quantitative agreement over the entire investigated range of $p$, numerically confirming the correspondence between the deterministic doubled-state evolution and the squared-Born trajectory ensemble at the level of the ensemble-averaged purity.
The reweighted trajectory averaged purity $\langle\mathcal P\rangle_{\tilde p_c}(t)$ decreases with increasing system size $n$ at low $p$.
As $p$ increases, the reweighted purity rises toward unity, with a sharper rise for larger $n$.
Compared with the Born-rule purity $\langle\mathcal P\rangle_{p_c}(t)$ in Fig.~\ref{Fig5-born-purity-large}, Fig.~\ref{Fig6-deterministic-density-mat-simulation} exhibits a sharper rise even for the much smaller system sizes accessible to the doubled-state calculation.
The finite-size sharpening provides a signature consistent with a purification phase transition, captured by the deterministic evolution without trajectory sampling.

Additional numerical results obtained using the stabilizer algorithm are presented in Appendix~\ref{app:comparison}.
At the same system size and evolution time, the purity rise shifts toward higher measurement probabilities under squared-Born weighting compared with Born weighting (Fig.~\ref{FigC2-covariance}).
Taken together, the finite-size sharpening in Fig.~\ref{Fig6-deterministic-density-mat-simulation} and the upward shift in $p$ provide numerical signatures consistent with a purification phase transition in the squared-Born ensemble; their physical interpretation and correspondence to replica-based descriptions are discussed in Sec.~\ref{sec:conclusions}.

\section{Discussion and Summary}\label{sec:conclusions}
The difference between the Born-rule (Fig.~\ref{Fig5-born-purity-large}) and squared-Born-weighted (Fig.~\ref{Fig6-deterministic-density-mat-simulation}) purities can be qualitatively interpreted in terms of the statistical-mechanics mapping of monitored quantum circuits~\cite{Jian2020,Bao2020}. In monitored Haar-random unitary circuits, reweighting the trajectory probabilities modifies the statistical-mechanics model of the circuit~\cite{Jian2020}. More specifically, the reweighting changes the local statistical weights and hence the bulk interactions of the effective statistical-mechanics model itself. Thus, different weightings of the same trajectory observable can lead to different phase transition points if the corresponding statistical-mechanics models exhibit phase transitions. A similar observation was reported in Ref.~\cite{Bao2020}. Although the unitary gates in our circuit are not Haar-random, a similar argument provides a qualitative understanding of our numerical results. From this perspective, it is interesting that distinct collective purification behavior can emerge solely from changing the statistical weights of quantum trajectories without modifying the underlying quantum circuit.

In summary, we constructed a deterministic nonlinear Kraus-type equation in a doubled Hilbert space. Postselection on a common measurement record for the two replicas, followed by normalization, generates the squared-Born trajectory distribution and makes the Kraus evolution nonlinear.

Furthermore, we numerically investigated the single-shot dynamics from the perspective of purification. A key finding is that the single-shot dynamics
captures the signature of a purification
phase transition without stochastic trajectory sampling.
Reweighted stabilizer simulations reproduce the purity obtained from the deterministic evolution within numerical accuracy.
At the same system size and evolution time, squared-Born weighting suppresses purification at intermediate measurement probabilities and shifts the finite-size purification crossover toward higher measurement probabilities compared with Born-rule averaging. 

The statistical-mechanics picture discussed above suggests that the observed shift originates from the modification of the effective bulk interactions induced by trajectory reweighting. More generally, varying the statistical weights of quantum trajectories may explore the relationship between the properties of individual trajectories and the collective behavior of monitored quantum circuits. In this sense, our work not only provides a deterministic formulation of purification dynamics in monitored quantum circuits but also offers a possible avenue for exploring the statistical properties of quantum trajectory ensembles.

\section*{ACKNOWLEDGMENTS}
This research was supported in part by JSPS KAKENHI Grant Numbers JP24K06878, JP24K00563, JP24K02948, JP21H04446, JP23K13026, JP26K06956 and CSIS in Tohoku University and Akita University. Hinata Yokoyama acknowledges the support from GP-Spin at Tohoku University.
The authors thank the Yukawa Institute for Theoretical Physics at Kyoto University. Discussions during the YITP workshop YITP-W-26-10 on ``Localisation 2026'' were useful in completing this work.

\section*{Data availability}
The data that support the findings of this article are not publicly available. The data are available from the authors upon reasonable request.

\appendix
\counterwithin{figure}{section}
\counterwithin{equation}{section}
\renewcommand{\theequation}{\thesection\arabic{equation}}
\renewcommand{\thefigure}{\thesection\arabic{figure}}
\section{Equivalence of purity dynamics in the two-site circuit}
\label{app:unitary-equivalence}

In the minimal model introduced in Section~\ref{minimal_model}, we employ the $XX$-only unitary $U_{XX}^{L(R)}$. 
In this appendix, we show that replacing this gate with
\begin{equation}
U_{XX+ZZ}^{L(R)}
=\exp\!\left[-i\frac{\pi}{4}
\left(X_{1}^{L(R)}X_{2}^{L(R)}+Z_{1}^{L(R)}Z_{2}^{L(R)}\right)
\right]
\end{equation}
does not change the trajectory probabilities or purities in the two-site model with only two time steps. 

Since $
\left[(X_{1}^{L(R)}X_{2}^{L(R)}),(Z_{1}^{L(R)}Z_{2}^{L(R)})\right]=0$, 
the $XX+ZZ$ gate can be decomposed as $U_{XX+ZZ}^{L(R)}=U_{ZZ}^{L(R)}U_{XX}^{L(R)}$ with 
$U_{ZZ}^{L(R)}=\exp\!\left[-i\frac{\pi}{4}
Z_{1}^{L(R)}Z_{2}^{L(R)}\right]$. 
Moreover, $U_{ZZ}^{L(R)}$ commutes with all the $Z$-basis measurement
operators $M_{\boldsymbol{m}}^{L(R)}$. The single-step Kraus operator
therefore satisfies
\begin{eqnarray}
K_{\boldsymbol{m},XX+ZZ}^{L(R)}
=M_{\boldsymbol{m}}^{L(R)}U_{XX+ZZ}^{L(R)}
=U_{ZZ}^{L(R)}K_{\boldsymbol{m},XX}^{L(R)}.
\end{eqnarray}
Because the same two-site bond is acted on at every time step,
$U_{ZZ}^{L(R)}$ also commutes with all subsequent $XX$ gates and measurement operators. 
For a complete trajectory $c$ consisting of $\alpha$ time steps, the accumulated Kraus operators are consequently related by
\begin{equation}
\widetilde{K}_{c,XX+ZZ}^{L(R)}
=\left(U_{ZZ}^{L(R)}\right)^{\alpha}
\widetilde{K}_{c,XX}^{L(R)}.
\end{equation}
The corresponding trajectory states are thus related by a unitary
transformation. 
Consequently, their Born probabilities $p_{c,XX+ZZ}=\Tr\!\left[
\widetilde{\rho}_{c,XX+ZZ}
\right], p_{c,XX}=\Tr\!\left[
\widetilde{\rho}_{c,XX}
\right]$ and normalized trajectory purities satisfy
\begin{align}
p_{c,XX+ZZ} &=
p_{c,XX},\\
\Tr\!\left[\left(\widetilde{\rho}_{c,XX+ZZ}\right)^2\right]
&=\Tr\!\left[\left(\widetilde{\rho}_{c,XX}\right)^2\right].
\end{align}
Therefore, the $XX$ and $XX+ZZ$ gates generate identical trajectory
probabilities and purity dynamics in the two-site model, for both the
Born and squared-Born ensembles.

This equivalence is specific to the two-site circuit. 
In a larger brickwork circuit, the $ZZ$ interaction on one bond does not generally commute with an $XX$ interaction subsequently applied to an adjacent bond.

\section{Trajectory-resolved purity and reweighting in stabilizer circuits}
\label{app:reweighting}
In this appendix, we explain how the purity averaged over the
squared-Born distribution can be evaluated from trajectories generated by a conventional stabilizer simulation. 
Since the stabilizer algorithm samples each trajectory $c$ according to its Born probability $p_c$, the squared-Born average can be obtained by assigning an additional weight $p_c$ to each sampled trajectory. 
Equations~(\ref{app:B1})--(\ref{app:B8}) derive the self-normalized estimator used
for this reweighting.  
Define $\mathcal{P}_c:=\mathcal{P}({\rho}_c)$, where
$\mathcal{P}(\rho)=\Tr[\rho^2]$ is the purity defined in the main text.

Suppose that $c(1),\ldots,c(N_s)$ are independent trajectories sampled
from a distribution $q_c$.  For sample $s$, write
$p_s:=p_{c(s)}$ and $\mathcal{P}_s:=\mathcal{P}_{c(s)}$.  The
finite-sample estimator is
\begin{equation}
    \widehat{\mathcal{P}}_{N_s}
    :=
    \frac{\frac{1}{N_s}\sum_{s=1}^{N_s}p_s\mathcal{P}_s}
    {\frac{1}{N_s}\sum_{s=1}^{N_s}p_s}.
\label{app:B1}
\end{equation}

The corresponding large-sample limit is
\begin{equation}
    \lim_{N_s\to\infty}
    \frac{\frac{1}{N_s}\sum_{s=1}^{N_s}p_s\mathcal{P}_s}
    {\frac{1}{N_s}\sum_{s=1}^{N_s}p_s}
    =
    \frac{\sum_c q_c p_c\mathcal{P}_c}
    {\sum_c q_c p_c}.
    \label{reweight_stab}
\end{equation}

For completeness, consider a partition of the possible trajectories into
groups $\mathcal{G}_1,\ldots,\mathcal{G}_M$, where all trajectories in the
same group have the same values of $p_c$ and $\mathcal{P}_c$.  For
$c\in\mathcal{G}_a$, write
\begin{equation}
    p_c=p^{(a)},\qquad \mathcal{P}_c=\mathcal{P}^{(a)}.
\end{equation}
Let $N_a(N_s)$ be the number of sampled trajectories that belong to
$\mathcal{G}_a$.  Then
\begin{align}
    \sum_{a=1}^{M}N_a(N_s)&=N_s, \\
    \frac{1}{N_s}\sum_{s=1}^{N_s}p_s
    &=\sum_{a=1}^{M}\frac{N_a(N_s)}{N_s}p^{(a)}, \\
    \frac{1}{N_s}\sum_{s=1}^{N_s}p_s\mathcal{P}_s
    &=\sum_{a=1}^{M}\frac{N_a(N_s)}{N_s}p^{(a)}\mathcal{P}^{(a)}.
\end{align}

Let $q_a:=\sum_{c\in\mathcal{G}_a}q_c$ be the sampling probability of
group $\mathcal{G}_a$.  By the law of large numbers,
\begin{equation}
    \frac{N_a(N_s)}{N_s}\xrightarrow[N_s\to\infty]{}q_a.
\end{equation}
This gives Eq.~(\ref{reweight_stab}).  In particular, when complete
trajectories are sampled according to their Born probabilities, $q_c=p_c$,
and therefore
\begin{equation}
    \widehat{\mathcal{P}}_{N_s}
    \xrightarrow[N_s\to\infty]{}
    \frac{\sum_c p_c^2\mathcal{P}_c}{\sum_{c'}p_{c'}^2}
    =\sum_c\tilde{p}_c\mathcal{P}_c,
    \qquad
    \tilde{p}_c:=\frac{p_c^2}{\sum_{c'}p_{c'}^2}.
\label{app:B8}
\end{equation}
Therefore, the squared-Born-weighted purity can be evaluated without modifying the trajectory-generation procedure of the stabilizer simulation. 
Each trajectory $c$ is generated according to the ordinary
Born probability $p_c$, and its purity $\mathcal{P}_c$ and probability $p_c$ are recorded. 
The squared-Born average is then obtained by reweighting each sampled purity by an additional factor $p_c$ and normalizing by the total reweighting factor, as expressed in Eq.~(\ref{app:B8}).

\section{Comparison between Born-rule and reweighted
results}
\label{app:comparison}
As a further numerical demonstration of the scalability of the
stabilizer formalism, we extend the calculations to system sizes beyond
those accessible to the deterministic doubled-state approach. Using the
self-normalized reweighting procedure described in
Appendix~\ref{app:reweighting}, we evaluate both the Born-rule and
squared-Born-weighted purity estimates for these larger systems.

\begin{figure}[t]
\centering
\includegraphics[scale=0.8]{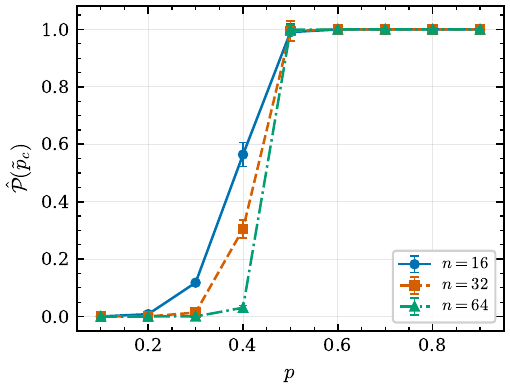}
\caption{Behaviors of purity averaged over the squared-Born
trajectory ensemble after $4n$ time steps, plotted as a function of the
measurement probability $p$ for $n=16,32$ and $64$.  Each point is
obtained from $\mathcal O(10^4)$ trajectories.}
\label{FigC1-stabilizer-reweighted-purity}
\end{figure}

\begin{figure}[t]
\centering
\includegraphics[scale=0.8]{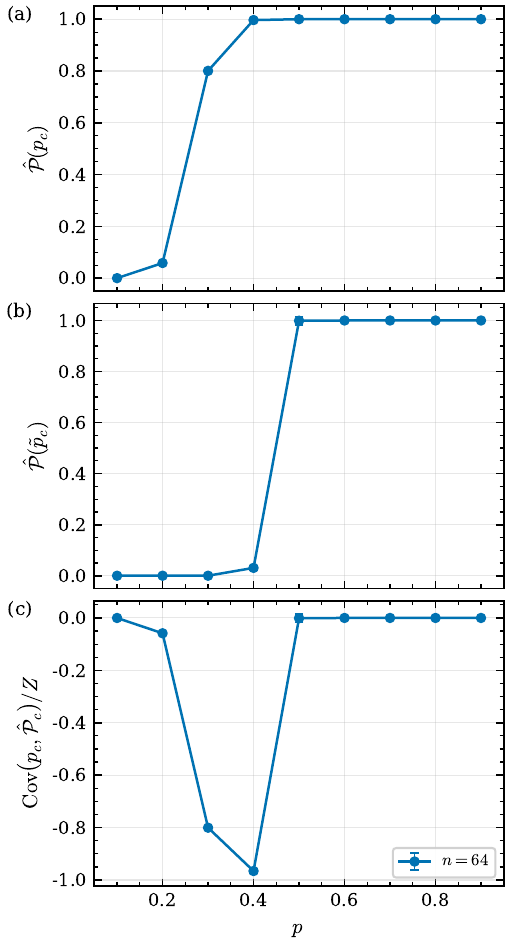}
\caption{
$p$-dependence of the physical quantities for a system
size of $n=64$ and $4n$ time steps.
Each data point was evaluated from $\mathcal O(10^4)$ trajectories.
(a) Purity averaged with the conventional Born probability $p_c$,
$\hat{\mathcal{P}}(p_c)$.
(b) Purity averaged with the squared-Born distribution
$\tilde{p}_c=p_c^2/Z$,
$\hat{\mathcal{P}}(\tilde{p}_c)$,
where $Z=\sum_c p_c^2$.
(c) Covariance between the trajectory probability $p_c$ and the
trajectory-dependent purity $\hat{\mathcal{P}}_c$, normalized by $Z$,
$\mathrm{Cov}(p_c,\hat{\mathcal{P}}_c)/Z$.
Compared with the conventional Born average, the onset of purity in the
reweighted average shifts toward higher measurement probabilities, while
the normalized covariance reaches its minimum around $p\simeq0.4$.
}
\label{FigC2-covariance}
\end{figure}
\subsubsection{Behavior of purity under reweighting for large system sizes}

In this subsection, we examine how the reweighted purity $\hat{\mathcal{P}}(\tilde{p}_c)$ behaves for larger system sizes. In the main text, we verified that the stabilizer simulations
reproduce the results of the nonlinear deterministic formulation
for small systems. We therefore extend the stabilizer calculations
to larger systems to investigate the expected system-size dependence
of the purity in the nonlinear deterministic formulation.

Figure~\ref{FigC1-stabilizer-reweighted-purity} shows the reweighted
estimate $\hat{\mathcal{P}}(\tilde{p}_c)$ as a function of the measurement
probability $p$ for $n=16,32$ and $64$ after $4n$ time steps.
The finite-size crossover becomes sharper with increasing system size,
with an increasingly step-like rise in purity.
At low $p$, the trajectory-averaged purity under squared-Born weighting
decreases with increasing system size.
At high $p$, the average approaches unity for all investigated sizes.
The larger-system results complement the finite-time trends observed
at $t=4n$ in Fig.~\ref{Fig6-deterministic-density-mat-simulation}.
Together, the numerical trends are consistent with a 
purification phase transition in the squared-Born trajectory ensemble.\\

\subsubsection{Numerical comparison between the Born-rule and the reweighted estimations in the stabilizer calculation}
Next, we use stabilizer simulations to examine the difference
between the Born-rule and reweighted purity estimates.
To quantify this difference, 
we introduce the following covariance between $p_c$ and $\mathcal{P}_c$, evaluated over the
Born-rule trajectory distribution, 
\begin{equation}
\mathrm{Cov}(p_c,\mathcal{P}_c)
\equiv
\sum_c p_c^2\mathcal{P}_c-\left(\sum_c p_c^2\right)\left(\sum_c p_c\mathcal{P}_c\right).
\label{eq:appC-covariance}
\end{equation}
Then, by considering the normalization factor $Z=\sum_c p_c^2$, the difference between the two trajectory
averages is given by
\begin{equation}
    \left\langle\mathcal{P}\right\rangle_{\tilde p_c}
    -
    \left\langle\mathcal{P}\right\rangle_{p_c}
    =
    \frac{\mathrm{Cov}(p_c,\mathcal{P}_c)}{Z}.
    \label{eq:appC-purity-difference}
\end{equation}
A negative covariance indicates that trajectories with relatively large
purities tend to have relatively small Born probabilities. Since the
reweighting changes the trajectory weight from $p_c$ to $p_c^2/Z$, these
low-probability, high-purity trajectories are further suppressed, resulting
in a reweighted purity smaller than the Born-rule purity.

In Fig.~\ref{FigC2-covariance}, we show the Born-rule estimate $\hat{\mathcal{P}}(p_c)$, the reweighted estimate $\hat{\mathcal{P}}(\tilde{p}_c)$, and the normalized covariance $\mathrm{Cov}(p_c,\mathcal{P}_c)/Z$ for $n=64$ and $4n$ time steps. Each data point was evaluated from $\mathcal O(10^4)$ trajectories. 
Compared with the Born-rule result in Fig.~\ref{FigC2-covariance}(a), the increase in the reweighted purity in Fig.~\ref{FigC2-covariance}(b) is shifted toward larger measurement probabilities and becomes more abrupt in the crossover region.

The normalized covariance shown in Fig.~\ref{FigC2-covariance}(c) becomes negative before the reweighted ensemble begins to purify and reaches its minimum around \(p\simeq0.4\). 
In this regime, the Born-rule purity has already begun to increase, whereas the reweighted purity remains low. 
This behavior indicates that trajectories with relatively large purities tend to have relatively small Born probabilities. 
The squared-Born weighting further suppresses these trajectories, thereby shifting the rapid increase of the reweighted purity toward larger measurement probabilities.

Thus, the difference between the Born-rule and reweighted results arises
from the change in the trajectory distribution from $p_c$ to
$\tilde{p}_c=p_c^2/Z$. 
The trajectory purity $\mathcal{P}_c$ is unchanged, while the relative contribution of each trajectory to the average is modified.


\bibliography{ref}
\end{document}